\documentclass[aps,prl,reprint,superscriptaddress,longbibliography]{revtex4-2}
\usepackage[T1]{fontenc}
\usepackage{amsmath,amssymb}
\usepackage{graphicx}
\usepackage{xcolor}
\usepackage{booktabs}
\usepackage{hyperref}

\begin{document}
\title{Structural origin of the positive sound dispersion in liquid iron}
\author{Noel Jakse}
\affiliation{Univ. Grenoble Alpes, CNRS, Grenoble INP, SIMaP, F-38000 Grenoble, France}
\author{Andreas Meyer}
\affiliation{Technische Universität München Forschungs-Neutronenquelle Heinz Maier-Leibnitz (FRM II),Heinz Maier-Leibnitz Zentrum (MLZ)}

\begin{abstract}

In order to interpret the positive sound dispersion (PSD) in liquid iron first-principles spin-polarized molecular dynamics are performed to train a machine-learning interatomic potential, enabling simulations of liquid Fe near melting with large cells to extend the longitudinal dispersion down to $q = 0.118\text{ \AA}^{-1}$, where calculated frequencies agree closely with inelastic X-ray scattering. A good agreement with self-diffusion coefficient and static structure factor obtained from neutron scattering is equally realized. Common-neighbor analysis shows that the persistence time $\tau$ of local icosahedral environments is comparable to the inverse longitudinal frequency near PSD onset $\omega_L\tau \approx 1)$. These results link local structural memory to frequency-dependent stiffening, suggesting that persistent icosahedral cages contribute to PSD. 
\end{abstract}
\maketitle

Iron is central to steels~\cite{raabe2024circular} and aluminium-based alloys~\cite{kotadia2025aluminium}, the two main categories of structural metallic materials widely used in automotive construction and the aerospace industries. 
As an impurity, Fe poses a challenge for closed-loop recycling of aluminium alloys~\cite{kotadia2025aluminium}, accumulating during repeated recycling and forming Fe-bearing intermetallics during casting, owing to its limited solubility, favoring damage initiation and formability~\cite{Jarry2018}.
In geophysics, liquid iron and iron-rich alloys such as Fe--Si provide reference systems for interpreting the density and sound speed of Earth's core~\cite{hirose2021light,ruban2013,nakajima2020,wilson2025innercore}.
Understanding mass transport and collective dynamics in metallic melts is therefore of utmost importance. 


Measuring the dynamics of molten iron is particularly demanding at simultaneously high temperatures and pressures~\cite{kuwayama2020}. 
Even near melting at ambient pressure, maintaining a stable molten sample and resolving weak inelastic or quasielastic signals remain challenging, so direct measurements of microscopic dynamics still remain scarce in the literature.
{Quasielastic neutron scattering (QENS) measurements~\cite{meyer2019} provide the only recent and direct benchmark for Fe self-diffusion in pure iron and Fe--C melts.
Inelastic x-ray scattering experiments by Hosokawa~\cite{hosokawa2008} remain the only measurements of longitudinal and transverse collective excitations, establishing positive sound dispersion (PSD) in liquid Fe near melting. 
The structural origin and underlying mechanisms of the PSD is still a matter of debate~\cite{inui2009,hosokawa2008}.}


Against this sparse experimental background, \textit{ab initio} molecular dynamics (AIMD) provides access to atomic configurations and time correlations from which scattering spectra and transport coefficients
can be computed directly. 
Density functional theory (DFT) based simulations \cite{hafner2008vasp} of liquid Fe remain challenging, as both the treatment of magnetism and the choice of exchange--correlation functional affect the calculated properties ~\cite{haas2009lattice,fu2019magnetism,li2022thermal}. 
Near melting, liquid iron is paramagnetic and retains local moments and short-range spin fluctuations, as indicated by magnetic neutron scattering~\cite{waseda,weber}. 
Marqu\'es \textit{et al.} showed that including spin polarization improves the description of the liquid near ambient
pressure~\cite{marques}. 
A second difficulty is obtaining the equilibrium volume. 
For ferromagnetic bcc Fe, both the local-density approximation (LDA) and the Perdew--Burke--Ernzerhof (PBE) generalized-gradient approximation have yielded equilibrium volumes below experiment~\cite{fu2019magnetism}. For the liquid, discrepancies in the calculated equation of state near ambient melting were also reported~\cite{li2022thermal}. 
Additionally, a major limitation of conventional AIMD is that the small simulation cells restrict the range of wave vectors accessible for collective excitations~\cite{marques}. 
In particular, the long wavelengths needed to probe the hydrodynamic regime directly lie beyond the reach of these simulations~\cite{marques}.

Classical molecular dynamics provides a way to reach these scales using reliable interatomic potentials.
Usually, for liquid iron, the latter are based on semi-empirical approaches involving a description of the electronic structure such as the pseudopotential-derived pair interactions~\cite{jakse1995} or many-body scheme within the embedded-atom method (EAM)~\cite{belonoshko1997,mendelev2003} to name a few. 
Machine-learning interatomic potentials (MLIP) extend this strategy by fitting a flexible representation of the potential-energy surface to electronic-structure data~\cite{mishin2021,behler2021}. 
Examples for Fe already include models trained on liquid configurations~\cite{byggmastar2022}.
Among recent developments, the Message Passing Atomic Cluster Expansion (MACE) method combines the atomic cluster expansion with higher-order equivariant message passing in a graph neural network~\cite{mace}.
The same architecture underlies pretrained foundation models such as MACE-MP-0, trained on a broad database of inorganic materials~\cite{batatia2025foundation}.  
For crystalline elemental Fe, MACE-based studies have examined bulk and defect properties and the effect of fine-tuning~\cite{echeverri2025,mohandas2026,liu2025macefe}, magnetic ordering and pressure-induced phase stability~\cite{ho2026mmace,ramakrishna2026mace}, as well as melting relations of pure Fe at Earth's core conditions~\cite{wan2026macefe}. 


Here, classical Molecular Dynamics (MD) simulations are performed with interactions built using MACE~\cite{mace} trained on spin-polarised AIMD data. 
Reproducible containerized versions of VASP, LAMMPS~\cite{thompson2022lammps}, and MACE were used~\cite{bissuel2026containers}. 
The objective is to perform simulations with larger cells to follow the departure from hydrodynamic sound propagation with close to \textit{ab initio} accuracy. 
{Upscale enables the validation of \textit{ab initio} scheme on experimental data such as the speed of sound that require to get closer to the hydrodynamic limit.    
The purpose is therefore to analyze reliably the relationship between local topology and collective dynamics to uncover a possible structural origin a positive sound dispersion in pure liquid Fe. 
Results show that the persistence of local icosahedral environments might be the structural origin of the positive sound dispersion.}

Spin-polarized \textit{ab initio} molecular dynamics (AIMD) simulations were performed using VASP~\cite{Kresse1993,vasp} in the canonical ensemble, with a parametrization similar to that used by Marqu\'es \textit{et al.}~\cite{marques}.
The electronic structure settings and molecular dynamics protocol are detailed in the Supplemental Material (SM) file.
Two $128$-atom AIMD simulations, carried out at $T=1800$\,K respectively with plane-wave cutoff of $300$ and $600$ eV, provide $20$\,ps of production trajectories for validating the MACE models, and assessing electronic structure convergence. 

\begin{figure}[tb]
\centering
\includegraphics[width=\columnwidth]{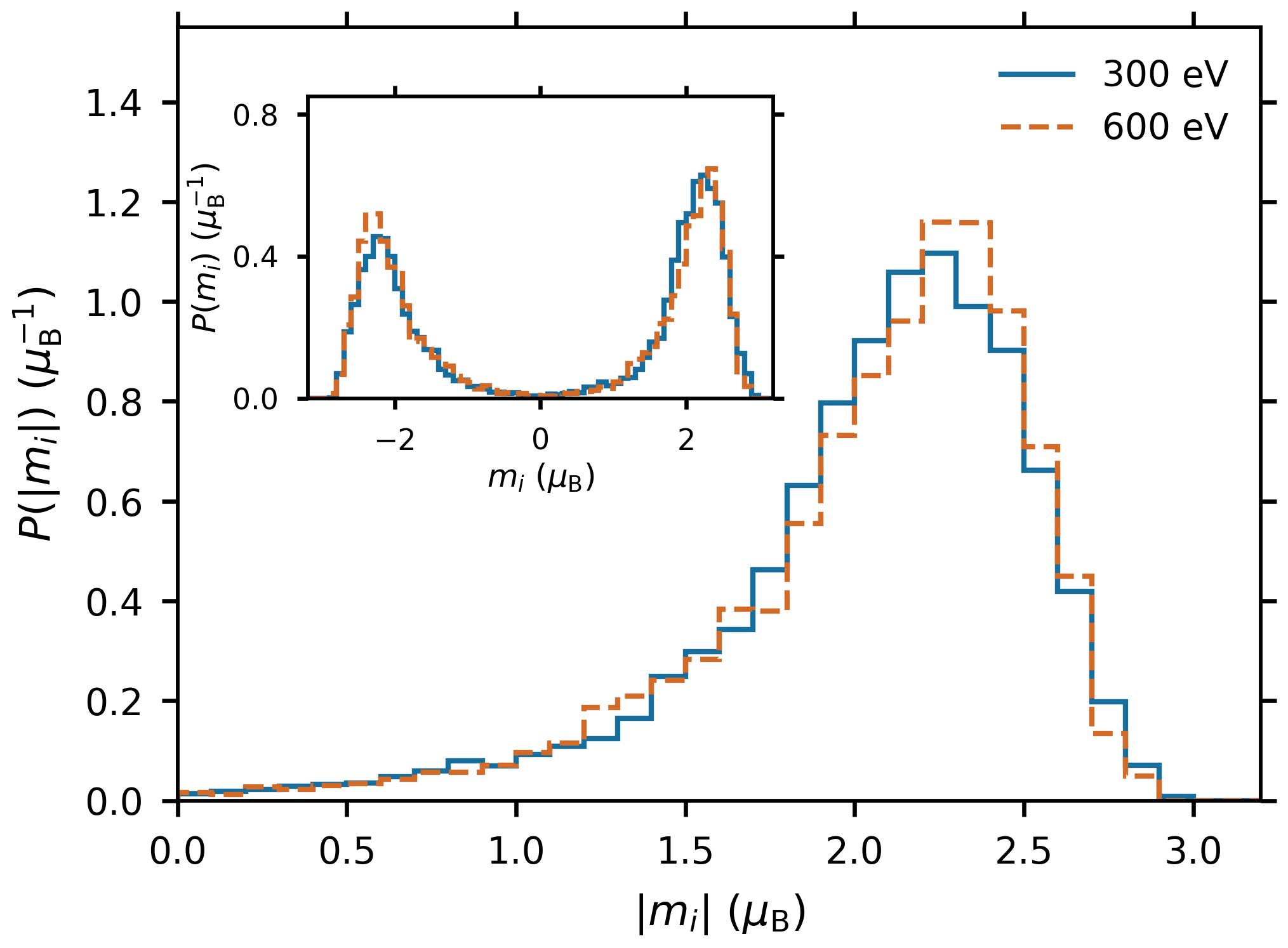}
\caption{Normalized distribution of projected local spin moments in liquid Fe from spin-polarized
AIMD at a target temperature of $1800$\,K for plane-wave cutoffs of
$300$ and $600$\,eV.
Inset: normalized distributions of signed moments $m_i$. Histograms use a common bin width of $0.10\,\mu_{\mathrm B}$. Each trajectory contains $200$ ionic steps and $128$ atoms, giving $25\,600$ atom--configuration values per cutoff.}
\label{fig:local-moments}
\end{figure}

Two $200$-step portions of the corresponding equilibrated trajectories at $300$ and $600$ eV were extracted for the statistical analysis of the projected local spin moments.[Fig.~\ref{fig:local-moments}] displays the distributions of moment magnitudes.
They closely overlap with mean values $\langle |m_i|\rangle$ of $2.051$ and $2.057\,\mu_{\mathrm B}$ per Fe atom, respectively. Neutron scattering studies reported moment estimates of approximately $1.2\,\mu_{\mathrm B}$ at $1893$\,K~\cite{waseda} and $1.9\,\mu_{\mathrm B}$ at $1873$\,K~\cite{weber}. The calculated amplitudes are close to the latter estimate, although the projected DFT moments and neutron-derived moments may have different definitions, and support the magnetic description used for the present AIMD simulations. 
The close agreement of the amplitude distributions supports using $300$\,eV for this observable under the conditions tested. 
The total cell magnetization typical of a paramagnetic state also depends on the signs of the local moments shown in the inset, whose imbalance slightly differs between the two trajectories. 
Such an asymmetry indicates a residual net projected moment in these finite trajectories, so establishing a paramagnetic ensemble would require more complete sampling of magnetic configurations. 
Further statistical and projection details are given in the SM.

A machine-learning interatomic potential was developed within the MACE framework~\cite{mace} and trained on a database assembled from the present AIMD simulations. 
The latter includes bcc states as well as stable and undercooled liquid states at various temperatures and pressures as described in the SM. 
The model uses equivariant message passing to represent the many-body interactions within a radial cutoff of
$4.0\,\text{\AA}$. 
The model uses two interaction layers, $128$ channels, a maximum angular momentum $L_{\max}=2$, and a correlation order of 3 and is fitted to energies, forces, and stresses. 
Loss weights, details of the settings and model performance are given in the SM.

The MACE model is first validated against AIMD at $T=1800$\,K with the same density on the pair-correlation function, $g(r)$, and the single-atom dynamics through the mean-square displacement, $R^2(t)=\langle|\mathbf r_i(t_0+t)-\mathbf r_i(t_0)|^2\rangle_{t_0}$, as well as velocity auto-correlation function, $\psi(t)=\langle\mathbf v_i(t_0+t)\cdot\mathbf v_i(t_0)\rangle_{t_0}$. 
Angular brackets denote the average over atoms and time origin $t_0$, $\boldsymbol{r}_i$ and $\boldsymbol{v}_i$ are the position and velocity of atom $i$. 
Under ergodic conditions, self-diffusion coefficients can be extracted from either functions. 
Whereas $R^2(t)$ describes the single-atom dynamics at long-times, $\psi(t)$ features the short-time scales, its Fourier transform being the vibrational density of states.  
MACE and AIMD results for the $128$-atom systems show an excellent agreement for the pair structure and single-particle dynamics at both time scales (see Fig. S4 in the SM).
The 2000-atom simulation highlights finite size effects on diffusion, for which the smaller systems sizes underestimate the diffusion~\cite{yehHummer2004}, while the local structure is not affected. 

Using direct solid--liquid coexistence simulations~\cite{morris1994melting,morris2002coexistence,sun2004kinetic}, a melting temperature $T_M=1864$\,K about $53$\,K (see Fig. S6 in the SM), above the experimental value of $1811$\,K~\cite{anderson1994liquidfe} was obtained. 
This MACE-predicted melting temperature can be considered also as the melting temperature of the present reference spin-polarized DFT scheme. 
The higher $T_M$ value comes mainly from the overestimation of the density of the DFT. 
Nevertheless, with a bcc crystalline density of $0.07899$\,\AA{}$^{-3}$ and liquid density of $0.07671$\,\AA{}$^{-3}$ seen in the equilibrium coexisting solid--liquid interface, a density drop at melting of $0.00243$\,\AA{}$^{-3}$ \textit{i.e.} departing by $2.89$\% only from the experimental estimation of $3.39\pm0.12\%$~\cite{abdullaev2020volumetric}.

\begin{figure}[tb]
\centering
\includegraphics[width=\columnwidth]{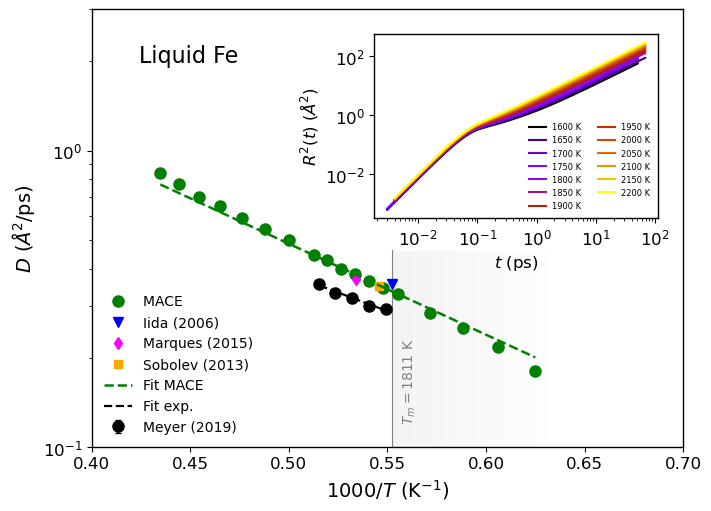}
\caption{Self-diffusion coefficient $D$ in liquid Fe versus inverse temperature. MACE results (green circles) for $N=2000$ atoms are compared with the QENS measurements of Meyer \textit{et al.}~\cite{meyer2019} (black symbols), the estimate of Iida \textit{et al.}~\cite{iida2006} (blue triangle), and the AIMD results of Marqu\'es \textit{et al.} (magenta diamond)~\cite{marques} and Sobolev and Mirzoev (orange square)~\cite{sobolev2013}. Dashed lines denote Arrhenius fits over the QENS temperature range, with the green line also showing the MACE extrapolation. The vertical line marks $T_m=1811$\,K and the shaded region denotes supercooling. Inset: mean-square displacement $R^2(t)$, between $1600$ and $2200$\,K.}
\label{fig:diffusion-arrhenius}
\end{figure}

Figure~\ref{fig:diffusion-arrhenius} displays the temperature dependence of the self-diffusion using $N=2000$ atoms, which is extracted from the long-time slope of the mean-square displacement, $R^2(t)\simeq 6D t$.
The inset shows the evolution of $R^2(t)$ in the whole temperature range. 
The so-called cage-effect, \textit{i.e.} the crossover from short-time ballistic motion to diffusive regime at long times, is always significant, revealing a significant persistence of the first-neighbor cages that tends to reduce diffusion.  
Near melting, the simulated values lie close to the earlier AIMD estimates ~\cite{marques,sobolev2013}, as well as a value inferred from thermodynamic considerations using a hard-sphere model~\cite{iida2006}. 

{Diffusion coefficients are systematically slightly larger than the QENS values~\cite{meyer2019}, which may be attributed to the higher apparent melting temperature of the MACE model (see Fig. S6 in the SM).
More importantly, over the temperature interval spanned by the QENS data, Arrhenius fit in the form $D=D_0\exp[-E_a/(k_{\mathrm B}T)]$ lead to $E_a\simeq0.58$\,eV per atom, compares well with the experimental value of $0.540\pm0.034$\,eV per atom~\cite{meyer2019}. 
Moreover, good agreement with experiment is seen for relaxation times, extracted from the self intermediate scattering functions (see  in Fig. S5 in the SM).
At the highest simulated temperatures, $D$ starts to deviate upwards, which may be interpreted as the liquid entering a free diffusion regime~\cite{demmel2021relaxation,demmel2025diffusion}. 
}   

\begin{figure}[tb]
\centering
\includegraphics[width=\columnwidth]{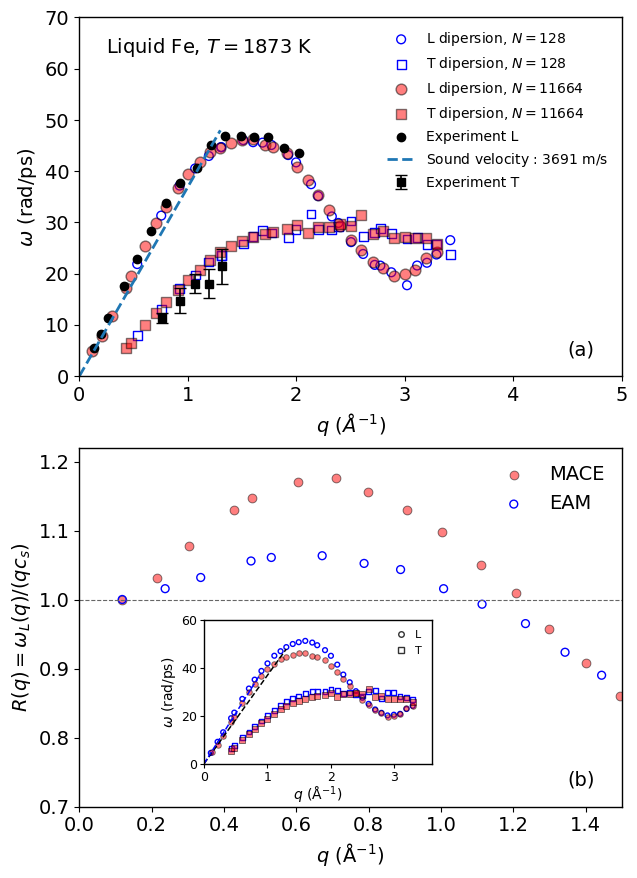}
\caption{Collective dynamics of liquid Fe at $1873$\,K.
(a) Longitudinal (circles) and transverse (squares) dispersion
relations of MACE simulations for $N=128$ (open blue symbols) and $N=11664$ (filled red
symbols), compared with IXS results near melting (black symbols)~\cite{hosokawa2008,hosokawa2015transverse}. 
The dashed line is the linear reference $\omega=c_s q$, estimated from the origin and
the lowest-$q$ longitudinal point. (b) Normalized longitudinal phase velocity $R(q)$
for MACE (filled red circles) and EAM potential~\cite{mendelev2003} (open blue
circles), both for $N=11664$. 
The horizontal dashed line marks $R=1$. The inset shows the longitudinal (circles) and
transverse (squares) dispersions for both models. The dashed lines show
$\omega=c_s q$ for MACE (black) and EAM
(blue).}
\label{fig:collective-dynamics}
\end{figure}

Fig.~\ref{fig:collective-dynamics}(a) shows the longitudinal and transverse dispersion curves of MACE with $N=128$ and $N=11664$ atoms. 
The larger simulation cell was chosen to reach the small-$q$ range similar to the IXS experiments~\cite{hosokawa2008} for comparison. 
Dispersion branches of both simulations nearly coincide over their common wave-vector range, with no visible size dependence. 
The longitudinal frequencies agree closely with the IXS measurements, particularly at small $q$. 
Finite-frequency peaks in the transverse current spectra corroborate the propagating transverse excitations inferred from IXS~\cite{hosokawa2015transverse}, with somewhat higher calculated frequencies. 
A linear fit through the origin and the lowest-$q$ longitudinal point of the larger cell gives a sound velocity estimate of $3691\,\mathrm{m\,s^{-1}}$ at $1873$\,K, about $3.4\%$ below the ultrasonic value of $3820\pm3\,\mathrm{m\,s^{-1}}$ reported at the melting point by Nasch \textit{et al.}~\cite{nasch1994sound}.
At finite $q$, the longitudinal branch rises above this linear reference, confirming the positive sound dispersion observed by IXS~\cite{hosokawa2008}.



To characterize the PSD more quantitatively, Fig.~\ref{fig:collective-dynamics}(b) shows the normalized longitudinal phase velocity $R(q)=\omega_L(q)/(q c_s)$, $\omega_L(q)$ being the longitudinal dispersion branch shown in the Inset, and $c_S$ the sound velocity determined as above. 
For comparison, a simulation was performed in the same thermodynamic conditions with the EAM potential of Mendelev~\cite{mendelev2003}, used very recently to study the collective dynamics of liquid Fe under high pressure~\cite{demchuk2026}. 
For this large cell, the smallest wave vector is $q_{0}=0.118\,\text{\AA}^{-1}$, for which the hydrodynamic limit may still not be reached. 
However,  $q_{0}$ is small enough to be taken here as a reference for estimating $R(q)$ at larger $q$.
Values of $R(q)$ above $1$ in the propagative region features a PSD. 
For MACE, $R(q)$ shows a maximum located around $q_{\max}\simeq0.7\,\text{\AA}^{-1}$, $18\%$ higher than the reference, close to the approximately $20\%$ reported by Hosokawa \textit{et al.}~\cite{hosokawa2008collective}. 
IXS analysis places the approach to the high-frequency sound velocity at slightly larger wave vectors, $q=0.8$--$1.0\,\text{\AA}^{-1}$.
The EAM-MD simulation gives a sound velocity of $4278\,\mathrm{m\,s^{-1}}$, about $12\%$ above experiment~\cite{nasch1994sound}, and displays a PSD much smaller and shallower than MACE, \textit{i.e.} about $6\%$ around the same wave vector. 
This is consistent with previous EAM simulations~\cite{bryk2012} identifying a positive deviation near $q=0.6\,\text{\AA}^{-1}$.

\begin{figure}[tb]
\centering
\includegraphics[width=\columnwidth]{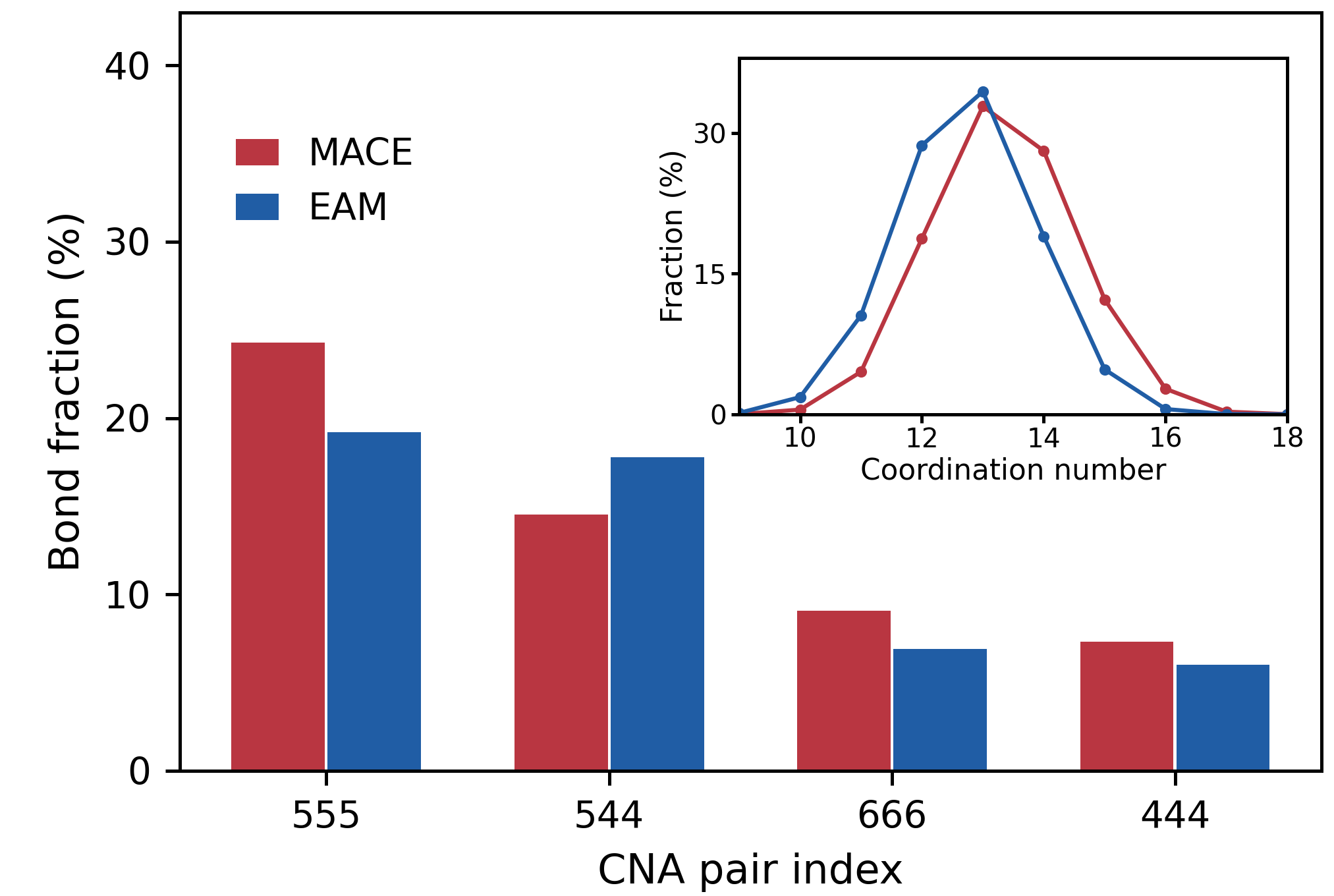}
\caption{Local structure in liquid Fe at $1873$\,K for MACE (red) and EAM (blue).
Fractions of all nearest-neighbor bonds classified as $555$,
$544$, $666$, or $444$~\cite{faken1994cna}. The inset shows the coordination-number
distributions.}
\label{fig:cna-mace-eam}
\end{figure}

To elucidate the influence of the microscopic structure on these dynamic features, the topology and persistence of local environments is characterized using bond-based common-neighbor analysis (CNA)~\cite{faken1994cna}.
The distributions of coordination numbers in Figure~\ref{fig:cna-mace-eam}enabling to establishenabling to establish, indicate average values of $13.4$ and $12.7$ respectively for MACE and EAM, a first indication that the two models give rise to a different local topology. 
The CNA analysis reveals a stronger and better defined icosahedral ordering for MACE with more 555 and fewer 544 pairs. The higher abundance of 666 pairs for MACE with a coordination close to $14$ points towards Frank-Kasper (FK) polytetrahedral ordering~\cite{frank1958sphere}.
Mainly, Z12 (the icosahedron with $12$ pairs 555), Z14 ($12$ pairs 555 and $2$ pairs 666), and Z15  ($12$ pairs 555 and $3$ pairs 666) are detected in the MACE simulations. 
From a sampling of $10$ configurations regularly spaced in time, the MACE simulation contains on average $388$ perfect and defective FK clusters, involving $34\%$ of the atoms.
By contrast, the EAM simulation contains on average $217$ FK with more Z12, which is consistent with the lower coordination number, and involve $29\%$ of the atoms. 


The PSD shown in Fig.~\ref{fig:collective-dynamics}(b) might be consistent with stiffening if the local cages can rearrange during slow excitations but retain their structure during faster ones.
Following this viscoelastic picture, structural rearrangements relax the longitudinal stress when $\omega_L(q)\tau_\alpha\ll1$, where $\tau_\alpha$ is the structural relaxation time. 
When $\omega_L(q)\tau_\alpha\gg1$, the structure is effectively frozen on the time scale of the excitation, giving a stiffer response. 
The crossover occurs around $\omega_L(q)\tau_\alpha\sim1$~\cite{scopigno2005liquidmetals}. 
Persistence times are found to be $54$, $32$, and $26$\,fs for Z12, Z14, and Z15 with MACE, and $39$, $29$, and $22$\,fs with EAM (see Fig. S7). 
Near $q=0.5\,\text{\AA}^{-1}$, the longitudinal frequencies give $\omega_L\tau_{\mathrm{Z12}}\simeq1.1$ for MACE and $0.9$ for EAM, consistent with a viscoelastic crossover. 
At the MACE PSD maximum, $\omega_L\tau_{\mathrm{Z14}}\simeq1$ also. 
At the onset of positive sound dispersion (PSD), near $q=0.4\,\text{\AA}^{-1}$, the product of the longitudinal angular frequency and the Z12 memory time was close to unity for both potentials (1.06 for MACE and 0.90 for EAM). 
Z14, the most common of the higher-coordination motifs, relaxes faster. 
For MACE, its 32 fs memory time gave \(\omega_L\tau_{Z14}\approx0.96\) at the PSD maximum near $q=0.7\,\text{\AA}^{-1}$. 
These results for both models support the hypothesis that local structural persistence contributes to the frequency dependence of sound propagation, the larger PSD amplitude with MACE could be attributed to the stronger and better defined icosahedral ordering.

In summary, it was shown how machine-learning interatomic potentials within the MACE approach can extend the length and time scales accessible to spin-polarized \textit{ab initio} simulations and connect local structure to collective dynamics in liquid Fe. 
The longitudinal phase velocity near melting exceeds the low-$q$ sound-speed estimate by up to $18\%$ with MACE and $6\%$ with EAM, with both maxima near $q=0.7,\text{\AA}^{-1}$. 
In both models, the persistence time of local icosahedral environments is comparable to the inverse longitudinal frequency near the onset of PSD, supporting the hypothesis that the persistence of local cages contributes to the frequency dependence of sound propagation. 
The prevalence and the longer persistence of FK environments in MACE suggest that more pronounced icosahedral order may contribute to its PSD amplitude, close to the approximately $20\%$ excess reported by inelastic x-ray scattering~\cite{hosokawa2008collective}. 
Future work could focus on improving the DFT exchange--correlation functionals used to generate reference data~\cite{almeida2023} closer to experimental values and to use active learning to select the most informative configurations for training~\cite{jose2024activelearning}.

We acknowledge CINES, IDRIS and TGCC under project No. A0200907211 and A0180907211, INP2227/72914/gen5054, as well as CIMENT/GRICAD for computational resources. This work has been partially supported by MIAI Cluster (ANR-23-IACL-0006). Financial support under the French-German Project PRCI ANR-DFG SOLIMAT (ANR-22-CE92-0079-01), and  discussions within the French collaborative network in artificial intelligence in materials science GDR CNRS 2123 (IAMAT) are also acknowledged. This work was supported by the French government “France 2030” initiative, under the DIADEM program managed by the “Agence Nationale de la Recherche” (ANR-22-PEXD-0015, DIAMOND)

\bibliographystyle{apsrev4-2}
\bibliography{Fe_liquid}
\end{document}


\title{Supplemental Material for Structural origin of the positive sound dispersion in liquid iron}
\author{N. Jakse}
\affiliation{Univ. Grenoble Alpes, CNRS, Grenoble INP, SIMaP, F-38000 Grenoble, France}
\author{Andreas Meyer}
\affiliation{Technische Universität München Forschungs-Neutronenquelle Heinz Maier-Leibnitz (FRM II),Heinz Maier-Leibnitz Zentrum (MLZ)}
\maketitle

\section{Density Functional Theory based calculations}

Pure liquid iron was studied by means of \textit{ab initio} molecular dynamics (AIMD) within the framework of density functional theory (DFT), using the Vienna \textit{Ab initio} Simulation Package (VASP)~\cite{Kresse1993,vasp}.
The projector augmented-wave (PAW) method was used to describe the electron--ion interaction~\cite{paw}.
It contains eight valence electrons with a reference atomic configuration of $3d^7 4s^1$.
The reference simulations used a plane-wave cutoff of $300$\,eV, and a value of $600$\;eV was used for validation purpose (see below). 
Exchange and correlation effects were taken into account through the Perdew--Burke--Ernzerhof (PBE) generalized-gradient approximation~\cite{perdew1996pbe}
Only the $\Gamma$ point was used to sample the Brillouin zone as supercells of with $128$ atoms were used and mostly disordered states were considered.  
Spin polarization was treated explicitly within a collinear description, with symmetry disabled. 
All initial local spin moments were aligned along the same quantization axis with a magnitude of $2.7\,\mu_{\mathrm B}$ per Fe atom.
The Vosko--Wilk--Nusair spin interpolation of the correlation energy~\cite{vosko1980accurate} was used.
The present settings of the calculations are similar to the spin-polarized approach of  Marqu\'es \textit{et al.}~\cite{marques} used for liquid iron near melting. 

The phase-space trajectories were generated by integrating the equations of motion using the velocity form of the Verlet algorithm~\cite{Verlet1967}, with a time step of $1.5$\,fs. 
The simulations were carried out in a cubic cell containing $N=128$ Fe atoms, with periodic boundary conditions in all three directions. 
The reference trajectories were generated in the canonical ensemble using a Nos\'e thermostat~\cite{Nose1984} at several densities and temperatures.
A longer AIMD simulation with a plane-wave cutoff of $300$\,eV, was performed at $1800$\,K in slight undercooling conditions, at a mean zero pressure atomic volume of $12.64$\,\AA$^3$ for validation purpose of the Machine Learning Interatomic Potentials (MLIP) models (see below).   
After equilibration, $20$\,ps of production wee performed, which provides the AIMD benchmark for validating the Message Passing Atomic Cluster Expansion (MACE) models on the structural, thermodynamic, and dynamic properties. 
An additional AIMD simulation was performed in the same conditions but with a plane-wave cutoff of $600$\;eV. 
Essentially no pressure and energy changes could be observed between $300$\;eV and $600$\;eV and two $200$-step segments were extracted from the respective equilibrated liquids to analyze the local spin moment $m_i$ of atom $i$. 
The latter is the signed sum of the $s$, $p$, and $d$ projections on atom $i$ from the converged configurations at each ionic step. 
Each segment yields $25600$ atom--configuration values, which are correlated within and between frames. 
As the two cutoffs were run on separate trajectories, the comparison shown in Table \ref{tab:moments}contain inherently differences in sampling. The corresponding distributions are shown in the main text.

\begin{table}[ht]
\caption{Projected local spin-moment statistics for the two corrected
$200$-step reference segments. All entries are in $\mu_{\mathrm B}$. $\langle|m_i|\rangle$ represents the mean local moment amplitude, s $m_{\mathrm{rms}}=\sqrt{\langle m_i^2\rangle}$, the root-mean-square moment, $\langle|m_{id}|\rangle$ the standard deviation, and $\langle|m_{id}|\rangle$ the mean absolute value of the signed $d$-channel contribution,$m_{id}$.}
\label{tab:moments}
\begin{ruledtabular}
\begin{tabular}{lrr}
Observable & 300 eV & 600 eV\\
\hline
$\langle|m_i|\rangle$ & 2.0509 & 2.0570\\
$m_{\rm rms}$ & 2.1039 & 2.1098\\
$\operatorname{sd}(|m_i|)$ & 0.4695 & 0.4689\\
$\langle|m_{id}|\rangle$ & 2.0551 & 2.0614\\
\end{tabular}
\end{ruledtabular}
\end{table}

The averages in Table~\ref{tab:moments} are taken over all atoms and ionic steps in each segment. For an observable $A_i(t_k)$, is defined as
\begin{equation}
\langle A_i\rangle =
\frac{1}{N N_{\mathrm{step}}}
\sum_{k=1}^{N_{\mathrm{step}}}\sum_{i=1}^{N} A_i(t_k),
\end{equation}
with $N=128$ and $N_{\mathrm{step}}=200$. The mean local moment amplitude is $\langle|m_i|\rangle$, while the root-mean-square moment is $m_{\mathrm{rms}}=\sqrt{\langle m_i^2\rangle}$. The width of the
amplitudes is quantified by their standard deviation,
\begin{equation}
\operatorname{sd}(|m_i|)=
\sqrt{\left\langle
\bigl(|m_i|-\langle|m_i|\rangle\bigr)^2
\right\rangle}.
\end{equation}
Finally, $m_{id}$ is the signed $d$-channel contribution to the projected local spin moment of atom $i$, and $\langle|m_{id}|\rangle$ is its mean absolute value. 

The $d$ projection dominates the local spin polarization.
The mean amplitudes differ by 0.3\%, while the fraction of positive moments is 58.0\% at 300 eV and 54.4\% at 600 eV. 
Neutron scattering measurements yielded local-moment estimates of approximately $1.2\,\mu_{\mathrm B}$ at $1893$\,K~\cite{waseda} and $1.9\,\mu_{\mathrm B}$ at $1873$\,K~\cite{weber}. 
The simulated mean amplitudes of $2.051$ and $2.057\,\mu_{\mathrm B}$ at $300$ and $600$\,eV, respectively,
are close to the latter estimate. 
Both experimental studies support the persistence of local moments in molten Fe, consistent with the simulation results, although the lower experimental estimate lies below the calculated amplitudes.
A more quantitative comparison would require matching the moment definition and magnetic scattering observable used in the experiment.

Table~\ref{tab:aimd-database} summarizes the thermodynamic states points used to construct the reference database for the training of the MACE MLIP. 
The bcc configurations sample crystalline environments, while the liquid trajectories cover supercooled and stable liquid states near ambient pressure. Additional compressed liquid configurations extend the sampling to short interatomic separations.
The combined AIMD trajectories yielded $36\,596$ configurations. 

\begin{table}[ht]
\caption{AIMD thermodynamics states used to build the reference database. 
Each listed temperature and pressure combination denotes a separate state point. The column $P$ gives the pressure range. 
All simulations contain $128$ Fe atoms and use a time step of $1.5$\,fs. 
The $1800$\,K, near-zero-pressure trajectory also provides the $20$\,ps AIMD validation benchmark.}
\label{tab:aimd-database}
\begin{ruledtabular}
\begin{tabular}{lrrl}
Phase or sampled environment & $T$ (K) & $P$ (GPa) & Production (ps)\\
\hline
bcc solid & 10 & $\simeq0$ & 1.5\\
bcc solid & 100 & -0.5 -- 2 & 2\\
bcc solid & 1000 & -0.75 -- 1 & 0.75\\
Supercooled liquid & 1600 &  -1.5 -- 40 & 9\\
Supercooled liquid & 1800 & -1 -- 100 & 30\\
Stable liquid & 2000 & $\simeq0$ -- 103 & 9\\
Stable liquid & 2200 & $\simeq0$ & 1 \\
Stable liquid & 2400 & $\simeq0$ & 1 \\
\end{tabular}
\end{ruledtabular}
\end{table}



\section{MACE training}

The MACE models were trained using MACE version 0.3.16~\cite{mace}. It uses a radial cutoff of $4.0$\,\AA, two interaction layers, $128$ channels, a maximum angular momentum of $L_{\max}=2$, and a correlation order of $3$.

The AIMD trajectories yielded a pool of $36596$ configurations as described above. 
A first model, named v1 was trained on a subset of $6000$ configurations sampled from this pool, which was split into 5400 configurations for training (90\%) and $600$ for validation (10\%).
A second model, named v2, was trained on a separate sample of $3000$ configurations from the same pool, using the same split ($2700$ for training and $300$ for validation).

These models were trained on energies, forces, and stresses, and the loss weights for energy,
forces, and stress were $1$, $10$, and $100$, respectively.
Training was configured for up to $400$ epochs using Adam with an initial learning rate of $10^{-3}$ and a weight decay of $5\times10^{-7}$. The \texttt{ReduceLROnPlateau} scheduler used a reduction factor of $0.8$ and a patience of $20$ epochs. The training and validation batch sizes were both one configuration.
Calculations used double precision (\texttt{float64}) on CUDA. Checkpoint retention and CPU model saving were enabled.
The settings enabled exponential moving averaging (EMA) and stochastic weight averaging (SWA) leading to a stage two begining at epoch 300 in both runs. The energy, force, and stress weights specified for the SWA stage were $1000$, $100$, and $10$, respectively.

\begin{figure}[ht]
\centering
\includegraphics[width=\linewidth]{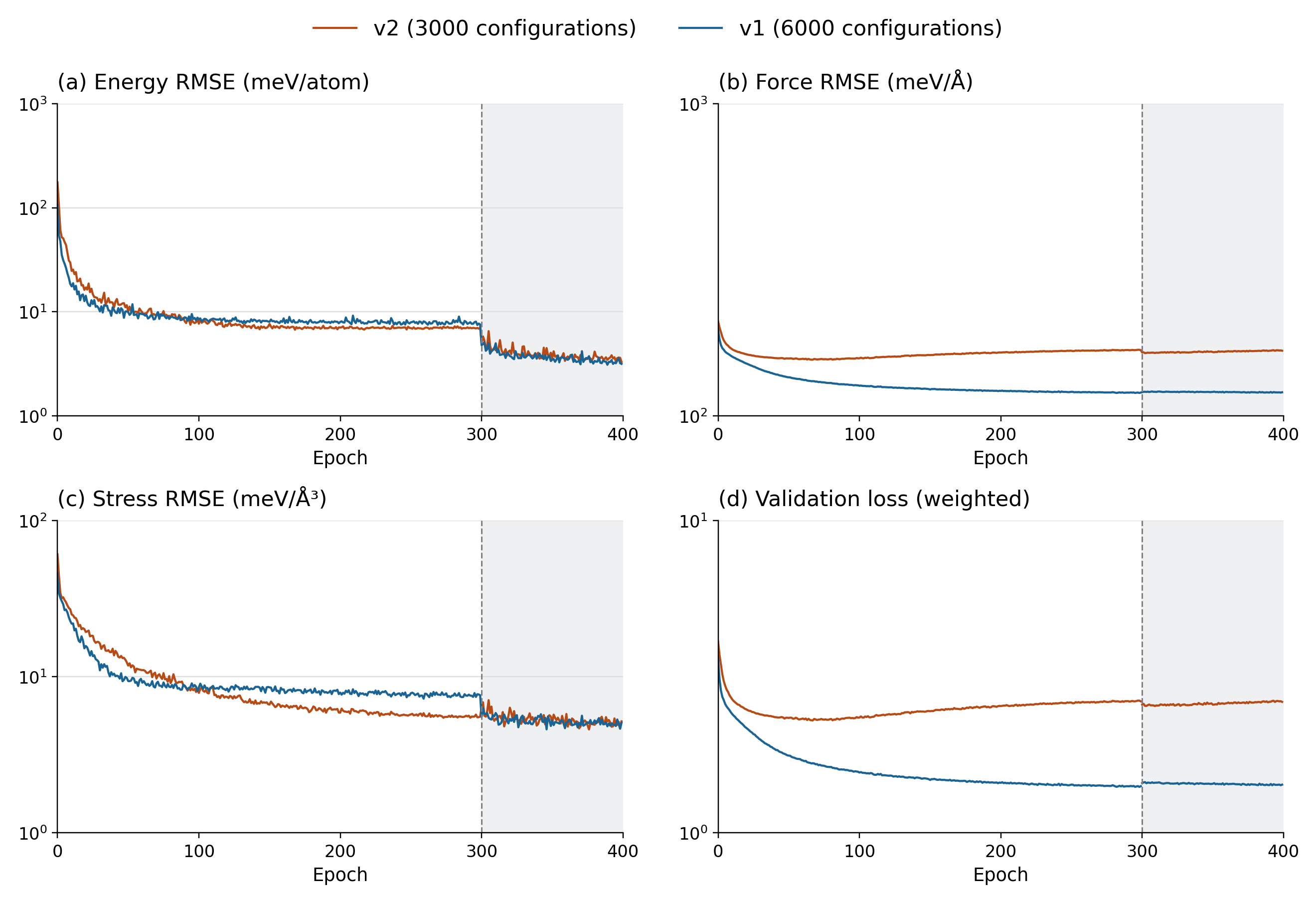}
\caption{Validation metrics by epoch for v1 ($6000$ sampled configurations), and  v2 ($3000$ sampled configurations), each evaluated on its own validation split. The shaded region begins at epoch 300 and indicates stage two (see text). All ordinate axes are logarithmic.}
\label{fig:mace-training-curves}
\end{figure}

Figure~\ref{fig:mace-training-curves} shows the validation metrics recorded during optimization. Both runs were resumed from checkpoints. For repeated epoch indices, the figure uses the last recorded evaluation.
The lower force RMSE of v1 is visible before the transition to stage two and persists through the remainder of training. 
By epoch 399, the validation energy errors are $3.16$ and $3.30$\,meV per atom for v1 and v2, respectively, and the stress errors are $5.08$ and $5.18$\,meV/\AA$^3$. 
The force errors are $119.05$ and $161.80$ \,meV/\AA. 
The weighted loss changes definition at the transition, so the two stages are plotted as separate segments.

Table~\ref{tab:mace-rmse} gives the errors from the checkpoint evaluations after training. 
For both models, stage two substantially reduces the validation errors in energy and stress, while the force error changes less. 
The stage-two models have comparable validation errors in energy and stress. 
The force RMSE is lower for the $6000$-frame model ($118.7$ versus $159.3$\,meV/\AA, a difference of about 25\% relative to the $3000$-frame model). 
These errors are measured on the respective validation splits.
It should be stressed that the $3000$-frame model undergo a slight overfitting, which is visible on the validation loss. 
This is obviously not the case for the the $6000$-frame model, v1, which will be used for the present study.

\begin{table}[ht]
\caption{Training and validation errors for the evaluated MACE checkpoints.
Energy RMSE is reported in meV per atom, force RMSE in meV/\AA,
relative force RMSE in percent, and stress RMSE in meV/\AA$^3$.
The epoch identifies the evaluated checkpoint for each training stage.}
\label{tab:mace-rmse}
\begin{ruledtabular}
\begin{tabular}{lrrlrrrr}
Model & Stage & Epoch & Split & Energy & Force & Rel.\ force & Stress \\
\hline
v1 (6000) & 1 & 298 & Train & 7.4 & 80.1  & 7.32  & 7.6 \\
          &   &     & Valid & 7.7 & 118.4 & 10.83 & 7.7 \\
          & 2 & 392 & Train & 3.2 & 78.2  & 7.15  & 4.9 \\
          &   &     & Valid & 3.4 & 118.7 & 10.85 & 5.0 \\
\hline
v2 (3000) & 1 & 67  & Train & 9.1 & 112.2 & 10.17 & 10.4 \\
          &   &     & Valid & 9.2 & 151.4 & 13.18 & 9.9 \\
          & 2 & 327 & Train & 3.8 & 79.1  & 7.17  & 5.4 \\
          &   &     & Valid & 3.9 & 159.3 & 13.87 & 5.3 \\
\end{tabular}
\end{ruledtabular}
\end{table}

\begin{figure}[ht]
\centering
\includegraphics[width=0.90\linewidth]{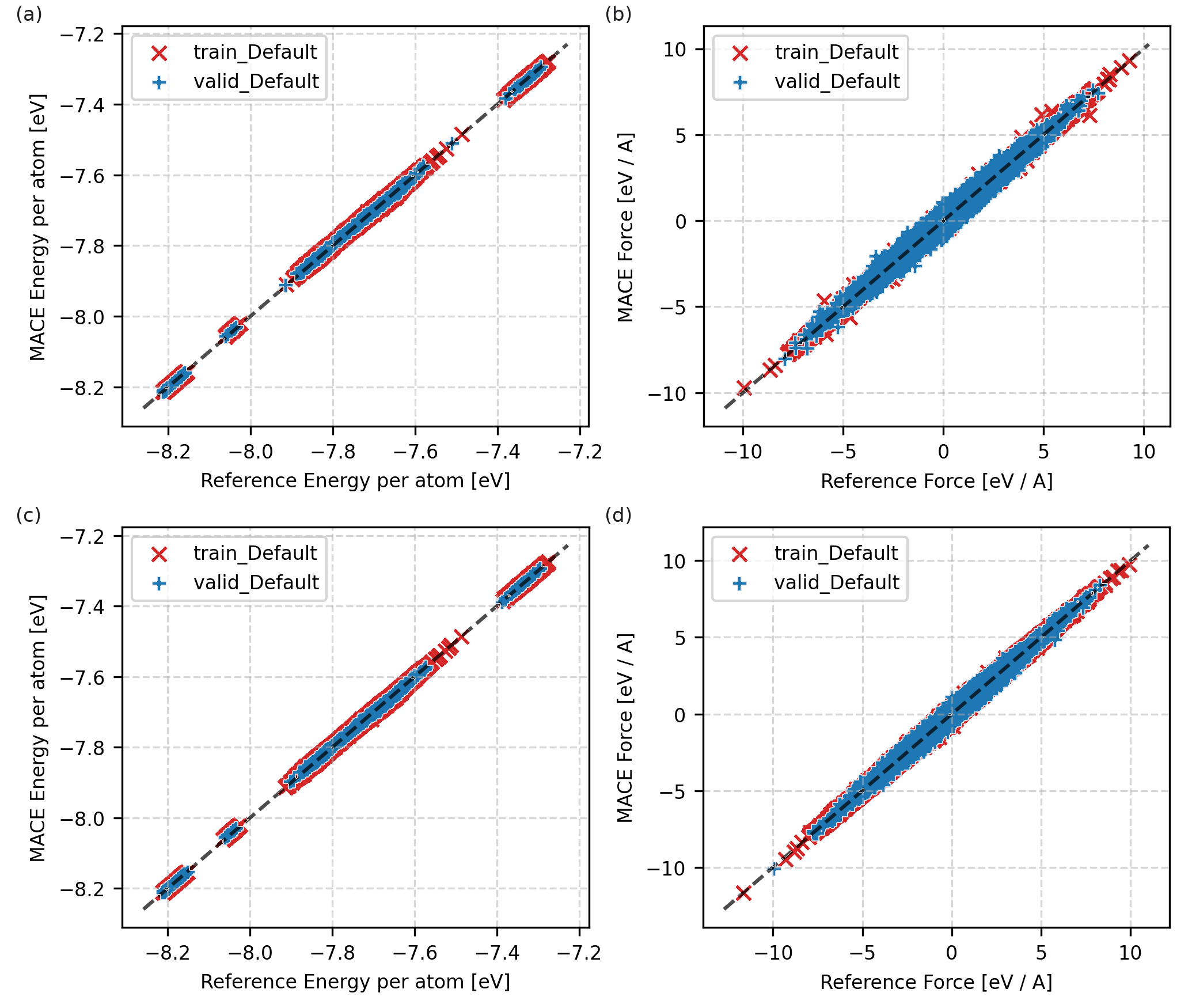}
\caption{Predicted MACE values versus spin-polarized DFT reference values for the stage-two checkpoints. Panels (a) and (b) show energy per atom and Cartesian force components, respectively, for
v2 ($3000$ sampled configurations, epoch $327$). 
Panels (c) and (d) show the corresponding quantities for v1 ($6000$ configurations, epoch $392$). Red crosses indicate training data and blue plus signs indicate the corresponding validation split. Dashed lines indicate equality between the MACE prediction and the DFT reference.}
\label{fig:mace-parity}
\end{figure}

The test--predict plots in Fig.~\ref{fig:mace-parity} show that both models follow the DFT energies across the sampled energy range. 
The distinct groups of energies are visible for both models. 
The validation RMSE reduces from $3.9$ to $3.4$\,meV per atom from v2 to v1. 
The predicted force components also follow the perfect test--predict line, with greater scatter than is apparent in the energy panels on their respective scales.
The force RMSE gives a quantitative comparison between the two models. 
It decreases from $159.3$ to $118.7$\,meV/\AA\ on their respective validation splits, whereas the training errors are close ($79.1$ and $78.2$\,meV/\AA). 

\section{Validation on liquid structure and single-particle dynamics}
\label{Sec:macevalidation}
\begin{figure}[ht]
\centering
\includegraphics[width=\linewidth]{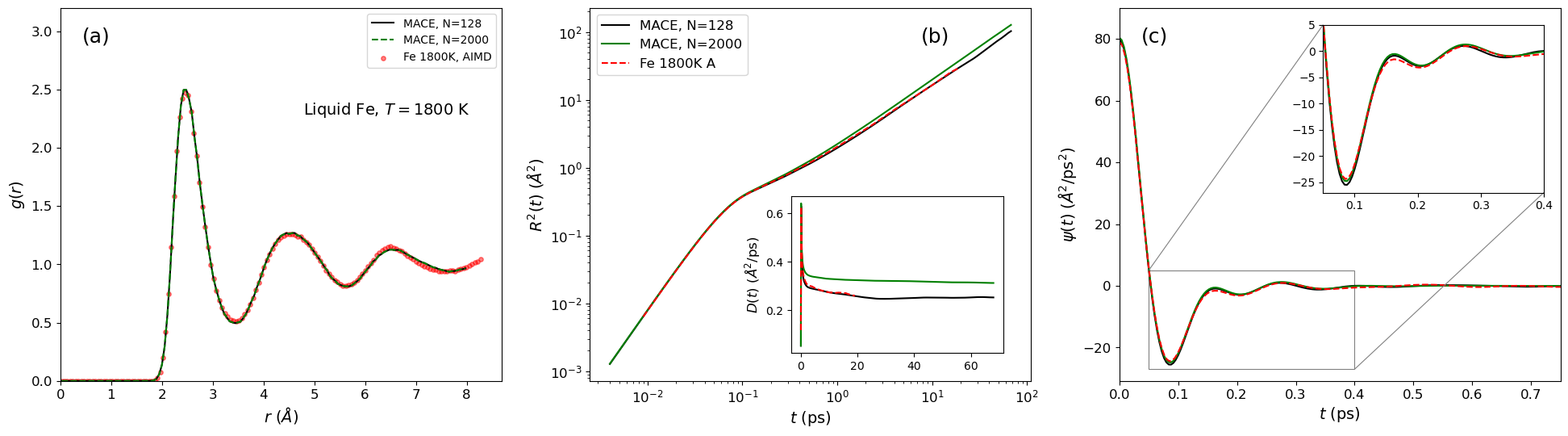}
\caption{Validation of the MACE v1 potential for the structure and
dynamics of liquid Fe at $T=1800$\,K. MACE molecular dynamics simulations
with $N=128$ and $N=2000$ atoms are compared with a spin-polarized AIMD
reference with $N=128$ atoms.
(a) Radial distribution function $g(r)$.
(b) Mean-square displacement $R^2(t)$, with the time-dependent diffusion
estimator $D(t)=R^2(t)/(6t)$ in the inset.
(c) Velocity autocorrelation function $\psi(t)$, with an enlarged view of its oscillatory region in the inset. The AIMD data shown here cover $20$\,ps of production with a time step of $1.5$\,fs. The MACE simulations use a time step of $1$\,fs, with $20$\,ps of equilibration followed by
$80$\,ps of production.}
\label{fig:mace-validation-1800K}
\end{figure}

Figure~\ref{fig:mace-validation-1800K} compares the equilibrium structure and single-particle dynamics obtained with MACE v1 and spin-polarized AIMD at the same temperature and the equilibrium atomic volume of the AIMD reference at this temperature. 
The radial distribution functions in Fig.~\ref{fig:mace-validation-1800K}(a) closely overlap over the main
peak and the two subsequent oscillations. 
Increasing the simulation box size from $128$ to $2000$ atoms produces no discernible change in these features of $g(r)$, indicating that the smaller cell already captures the local
pair structure.

The mean-square displacement is defined as
\begin{equation}
R^2(t)=\frac{1}{N}\sum_{i=1}^{N}
\left\langle
\left|\mathbf r_i(t_0+t)-\mathbf r_i(t_0)\right|^2
\right\rangle_{t_0},
\label{eq:msd}
\end{equation}
where $\mathbf r_i$ is the position of atom $i$, and the brackets denote an average over time origins $t_0$. The mean-square displacements in Fig.~\ref{fig:mace-validation-1800K}(b) agree closely at short times, from the ballistic regime through the sub-picosecond crossover associated with transient caging. 
At longer times, the MACE result for $N=128$ remains close to the AIMD reference over the shared time window. The larger MACE simulation exhibits a faster diffusion, as can be seen more clearly in the time-dependent estimator $D(t)=R^2(t)/(6t)$ in the inset.

The velocity autocorrelation functions, $\psi(t)=\langle\mathbf v_i(t)\cdot\mathbf v_i(0)\rangle$,
are likewise very similar [Fig.~\ref{fig:mace-validation-1800K}(c)]. MACE captures the pronounced negative minimum associated with backscattering by the transient cage and the subsequent damped
oscillations.
The enlarged view reveals only small differences in these short-time features. 
The Green--Kubo integral,
$D=\frac{1}{3}\int_0^\infty\psi(t)\,\mathrm{d}t$, gives $D=0.27$ and $0.33\,\text{\AA}^2\,\mathrm{ps}^{-1}$ for the smaller and larger MACE simulations, respectively. 
At $N=128$, the result is close to the AIMD reference.
The increase of $0.06\,\text{\AA}^2\,\mathrm{ps}^{-1}$ with cell size is consistent in sign with the hydrodynamic finite-size correction of Yeh and Hummer~\cite{yehHummer2004}.

Finally, these comparisons show that MACE v1 reproduces the AIMD pair structure and single-particle dynamics at the same system size and thermodynamic conditions. 
Increasing the simulation size reveals a well-known finite-size effect on self-diffusion, while the local pair structure resolved by $g(r)$ does not display any size effect.

\section{Comparison with experimental structure factor}

\begin{figure}[ht]
\centering
\includegraphics[width=\linewidth]{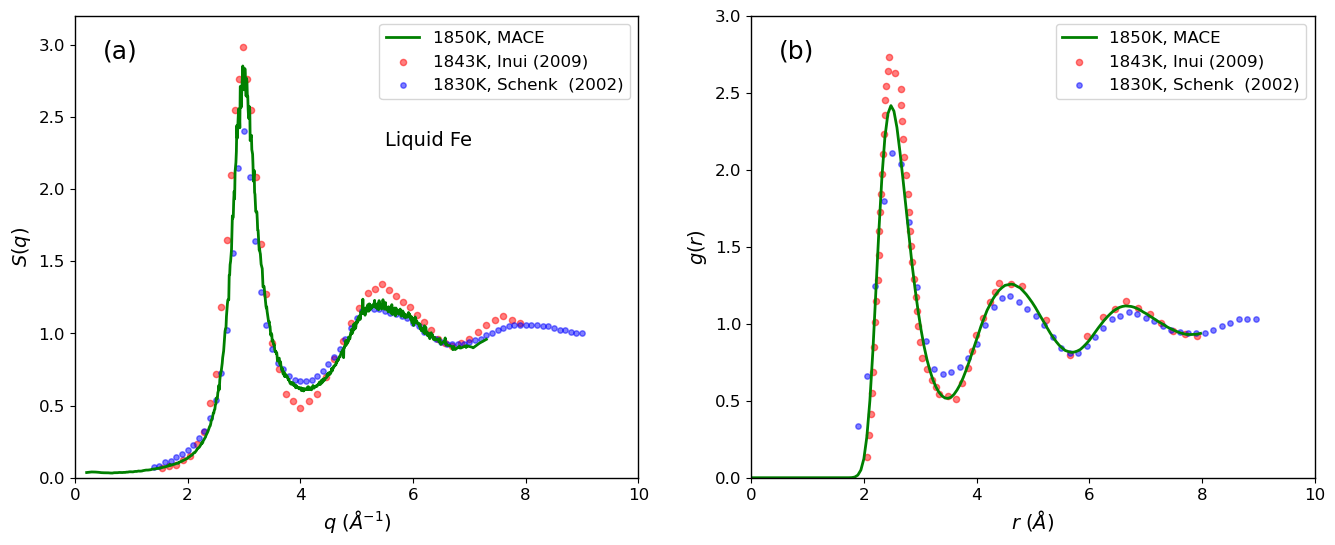}
\caption{Pair structure of liquid Fe near melting. (a) Static structure factor $S(q)$ and (b) radial distribution function $g(r)$. Results from MACE v1 at $1850$\,K (green lines) are compared with
the x-ray diffraction data of Inui \textit{et al.} at $1843$\,K (red circles)~\cite{inui2009} and the neutron diffraction data of Schenk \textit{et al.} at $1830$\,K (blue circles)~\cite{schenk2002}.}
\label{fig:mace-structure-exp}
\end{figure}

Figure~\ref{fig:mace-structure-exp} compares the pair-correlation function obtained with MACE v1 at $1850$\,K with two diffraction datasets at nearby temperatures. 
The principal peak of $S(q)$ lies near $q=3\,\text{\AA}^{-1}$ for all three curves. 
Its height in the simulation lies between the experimental values. 
The first minimum and the broader second maximum are also reproduced, with modest differences in amplitude between the three curves.

In real space, the first peak of $g(r)$ is located near $r=2.5$\,\AA. 
Its height is again intermediate between the x-ray and neutron results. The simulation follows the first minimum and the subsequent damped oscillations, with the first minimum closer to the x-ray result. Finally, the comparisons show that MACE v1 reproduces the main length scales of pair ordering near melting, with residual differences mainly in peak and minimum amplitudes. 

\section{Comparison with incoherent neutron scattering}

\begin{figure}[ht]
\centering
\includegraphics[width=\linewidth]{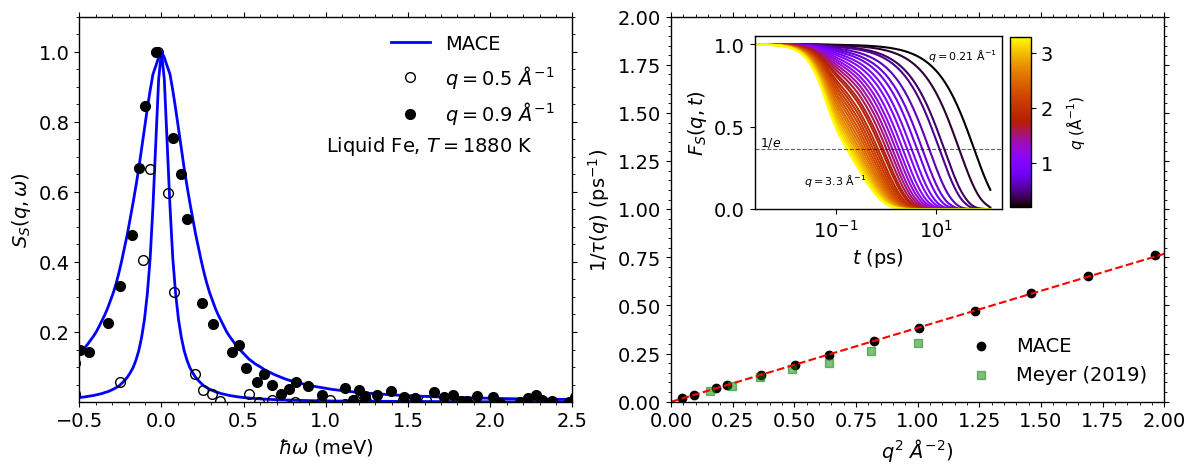}
\caption{Single-particle dynamics of liquid Fe near $1880$\,K. The left panel compares the MACE v1 self-dynamic structure factor $S_s(q,\omega)$ (blue lines) with the quasielastic neutron spectra of Meyer \textit{et al.} at $q=0.5\,\text{\AA}^{-1}$ (open circles) and $q=0.9\,\text{\AA}^{-1}$ (filled circles)~\cite{meyer2019}. The magnetic contribution, treated as constant in energy transfer, was subtracted from the experimental spectra. The right panel shows $1/\tau(q)$ versus $q^2$ for MACE (black circles) and Meyer \textit{et al.} (green squares). 
The dashed red line indicates the diffusive trend. 
The inset shows $F_s(q,t)$ from MACE for wave vectors from $0.21$ to $3.3\,\text{\AA}^{-1}$, with the horizontal line marking $F_s(q,\tau)=1/e$.}
\label{fig:mace-qens}
\end{figure}

Figure~\ref{fig:mace-qens} compares the single-particle dynamics obtained with MACE with the incoherent neutron spectra near melting.
The decay of $F_s(q,t)$ becomes faster as $q$ increases, as shown in the inset. At small $q$, the inverse relaxation time follows the diffusive relation $\tau^{-1}(q)\simeq D_s q^2$, obtained from
$F_s(q,t)\simeq\exp(-D_s q^2 t)$. 
In the wave-vector range shown in the right panel, the MACE relaxation rates follow the diffusive trend
and lie slightly above the experimental rates at the larger common $q$ values. Meyer \textit{et al.}
reported $D_s=0.319\pm0.012\,\text{\AA}^2\,\mathrm{ps}^{-1}$ for pure liquid Fe at $1880$\,K~\cite{meyer2019}.

In the frequency domain, the quasielastic line broadens between $q=0.5$ and $0.9\,\text{\AA}^{-1}$, consistent with the faster decay of $F_s(q,t)$ at larger $q$. 
MACE reproduces the contrast between the narrow and broad central peaks.

\section{Solid--liquid coexistence and melting temperature}

\begin{figure}[ht]
\centering
\includegraphics[width=\linewidth]{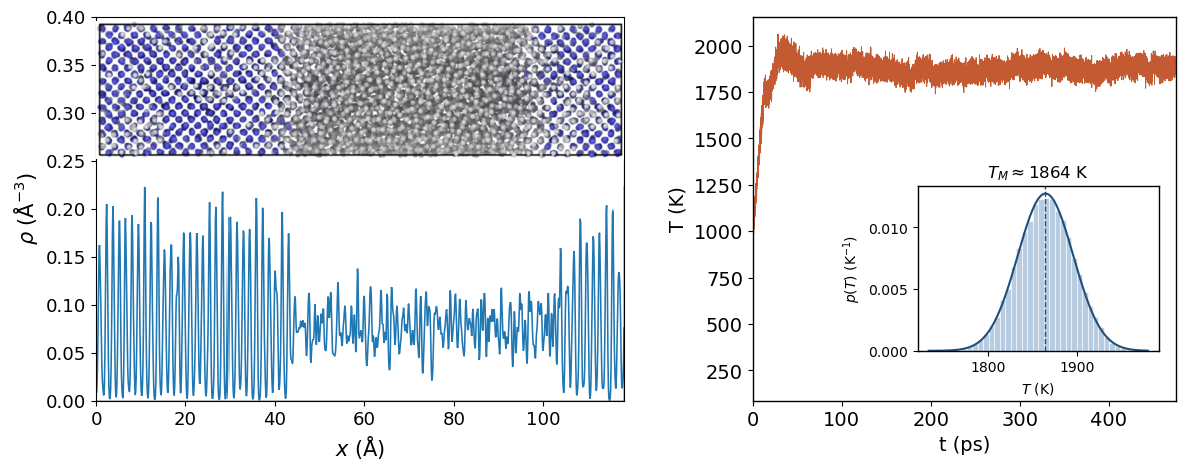}
\caption{Direct solid--liquid coexistence in a periodic cell containing $8000$ Fe atoms as shown in the snapshot. Left panel: atomic number density $\rho(x)$ along the direction normal to the two interfaces. Right panel: temperature along the simulation trajectory. The inset shows the distribution of temperatures sampled from $200$ to approximately $475$\,ps. The dashed line marks the resulting estimate $T_m \simeq 1864$\,K at $0$\,GPa.}
\label{fig:fe-melting-coexistence}
\end{figure}

The direct solid--liquid coexistence method introduced by Morris \textit{et al.}~\cite{morris1994melting} and developed further by Morris and Song~\cite{morris2002coexistence} and Sun \textit{et al.}
~\cite{sun2004kinetic} was used. The two-phase Fe simulation box was prepared by adapting
the selective melting procedure used by Becker \textit{et al.} for Zr~\cite{becker2020}. We started from an
elongated periodic bcc crystal containing $8000$ atoms in a $10\times10\times40$ unit cells geometry and heated one half until it melted while keeping the other half crystalline at a temperature just below the expected melting temperature. 
The molten half was cooled to a temperature just above the expected melting temperature.
Periodic boundaries produced two planar solid--liquid interfaces normal to $x$. 
After preparation, the thermostats were removed and the system was let evolve at fixed volume and enthalpy. 
At fixed enthalpy, solidification releases latent heat and melting absorbs it, allowing the temperature to relax toward coexistence when both phases persist ~\cite{alfe2009coexistence}. The coexistence temperature is estimated at zero pressure from the late-time averages where the thermodynamic parameters are steady with a coexistence always present.
Over the interval from $200$ to approximately $475$\,ps, the zero-pressure melting temperature is estimated as $1864$\,K. This is about $53$\,K above the experimental melting point of $1811$\,K~\cite{anderson1994liquidfe}.

The density profile in Fig.~\ref{fig:fe-melting-coexistence} shows pronounced oscillations on
either side of the slab, associated with crystalline planes. 
In the central region, between approximately $45$ and $105$\,\AA, the oscillations lose their regular spacing and the density fluctuates around $0.0767\,\text{\AA}^{-3}$, consistent with the disordered structure seen in the snapshot. 
The crystalline regions at the two ends of the profile are connected across the periodic boundary.

Over the same time window, the mean atomic number densities in the fixed slices $x=0$--$40$\,\AA\ (crystal) and $x=50$--$100$\,\AA\ (liquid) are $0.07899$ and $0.07671\,\text{\AA}^{-3}$, respectively.
Applying a linear correction for decompression and cooling along the melting curve, with published near-melting compressibilities and thermal expansion coefficients~\cite{wagle2018resistivity}, gives approximate zero-pressure densities of $0.07899$ and $0.07656\,\text{\AA}^{-3}$. 
The relative density drop $(\rho_{\mathrm{s}}-\rho_{\mathrm{l}})/\rho_{\mathrm{s}}$ remains about $2.89\%$, close to the experimental value of $3.39\pm0.12\%$~\cite{abdullaev2020volumetric}. 

\section{Intermittent persistence of local FK environments}

\begin{figure}[ht]
\centering
\includegraphics[width=\linewidth]{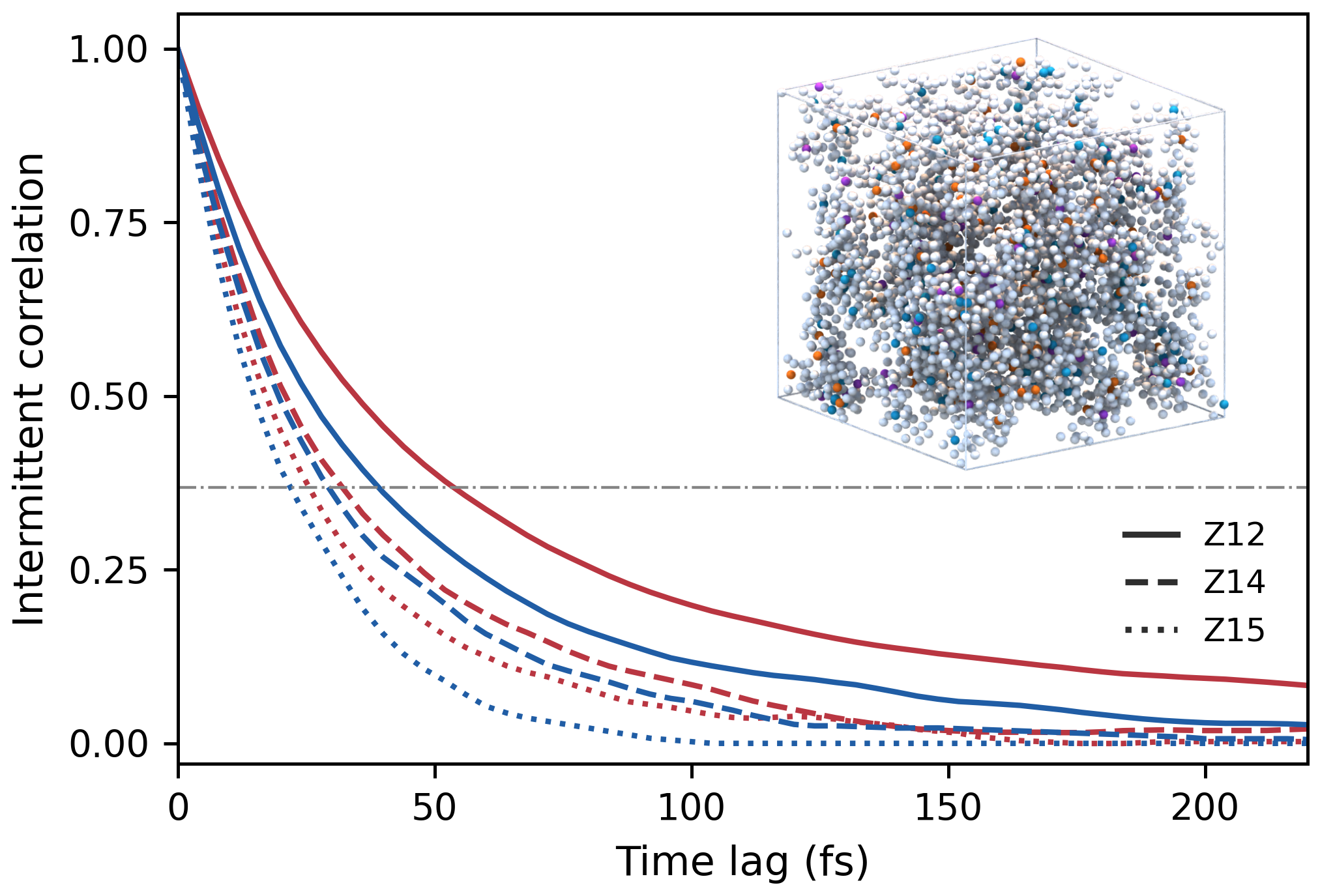}
\caption{Background-corrected intermittent correlations for perfect
Z12 (solid), Z14 (dashed), and Z15 (dotted) environments in liquid Fe at $1875$\,K.
Red curves denote MACE at $1875$\,K, and blue curves denote EAM. Each trajectory contains $2000$ atoms, with $901$ configurations sampled at $4$\,fs intervals. The horizontal
dash-dotted line marks $1/e$. The inset shows a snapshot from a
larger MACE simulation, colored by local CNA environments.}
\label{fig:cna-persistence}
\end{figure}

For each motif Z$i$, $P_i(t)$ is the conditional probability that an
atom has this motif after a delay $t$, given that it had the motif
at the time origin. The intermittent definition allows the motif
to disappear and reform on the same atom. Figure~\ref{fig:cna-persistence}
shows $[P_i(t)-p_i]/(1-p_i)$, where $p_i$ is the mean motif population.
The first crossing of $1/e$ gives persistence times of $54$, $32$,
and $26$\,fs for Z12, Z14, and Z15 with MACE, respectively, and
$39$, $29$, and $22$\,fs with EAM. The longest memory and the largest
difference between the models are found for Z12.

\bibliographystyle{apsrev4-2}
\bibliography{Fe_liquid}